\documentclass[fleqn,usenatbib]{mnras}

\usepackage{newtxtext,newtxmath}
\usepackage{amsmath}
\usepackage{color}
\usepackage{epsfig}
\usepackage{float}
\usepackage{graphicx}
\usepackage{morefloats}
\usepackage{natbib}
\usepackage{subfigure,multirow}
\usepackage{ulem}
\usepackage{url}	
\usepackage{CJK}
\usepackage{comment}

\usepackage[T1]{fontenc}

\DeclareRobustCommand{\VAN}[3]{#2}
\let\VANthebibliography\thebibliography
\def\thebibliography{\DeclareRobustCommand{\VAN}[3]{##3}\VANthebibliography}

\newcommand{\Msun}{{~\rm M_\odot}}
\newcommand{\Msunh}{{~\rm h^{-1}~M_\odot}}

\newcommand{\kpc}{~\rm kpc}

\newcommand{\gyrs}{~\rm Gyr}

\newcommand{\eagle}{\textsc{eagle}}

\newcommand{\magpie}{\textsc{magpie}}
\newcommand{\mrgas}{\textsc{L4\_{GAS}}}
\newcommand{\hrgas}{\textsc{L3\_{GAS}}}

\newcommand{\galform}{\textsc{galform}}
\newcommand{\healpix}{\textsc{HEALPix}}

\newcommand{\simRef}{Ref-L{\small 0100}N{\small 1504}}
\newcommand{\lcdm}{$\Lambda$CDM}

\newcommand{\gkai}[1]{\begin{CJK*}{UTF8}{gkai}\raisebox{.1em}{(}#1\raisebox{.1em}{)}\end{CJK*}}

\title[The plane of faintest satellite galaxies]{The Magpie project II: evolution of the plane of faintest satellite galaxies around Milky Way alike haloes}

\author[X. Zhao et al.]{
\parbox{\textwidth}{
    \mbox{Xu Zhao,$^{1,4}$}
    \mbox{Shi Shao \gkai{邵实},$^{2,1,3,4}$}\thanks{E-mail: shaoshi@nao.cas.cn}
    \mbox{Carlos S. Frenk,$^{3}$}
    \mbox{Hang Yang,$^{5}$}
    \mbox{Xiang-Xiang Xue,$^{1,2}$}
    \mbox{Qianyu Gan,$^{1,4}$}
    \mbox{Kang Xi,$^{6}$}
    \mbox{Qi Guo,$^{5}$}
    \mbox{Yizhou Liu,$^{5}$}
    \mbox{Liang Gao$^{5}$}
    and \mbox{Gang Zhao$^{1,2}$}
\vspace{.20cm}}\\
$^{1}$ National Astronomical Observatories, Chinese Academy of Sciences, Beijing 100012, People's Republic of China\\
$^{2}$ Institute of Astronomy and Physics, Inner Mongolia University, Hohhot 010021, People's Republic of China\\
$^{3}$ Institute for Computational Cosmology, Department of Physics, Durham University, South Road, Durham DH1 3LE, UK\\
$^{4}$ School of Astronomy and Space Science, University of Chinese Academy of Sciences, 19A Yuquan Road, Beijing 100049, People's Republic of China\\
$^{5}$ School of Physics and Astronomy, Beijing Normal University, Beijing 100875, People's Republic of China\\
$^{6}$ Institute of Astronomy, School of Physics, Zhejiang University, Hangzhou 310027, People's Republic of China
}

\date{Accepted XXX. Received YYY; in original form ZZZ}

\pubyear{2026}

\begin{document}
\label{firstpage}
\pagerange{\pageref{firstpage}--\pageref{lastpage}}
\maketitle

\begin{abstract}
The classical satellite galaxies of the Milky Way form a thin, kinematically 
coherent plane, known as the ``plane of satellites''. Whether this 
anisotropy extends to the much more numerous ultra-faint satellites has been 
difficult to test because observations and hydrodynamical simulations alike 
provide incomplete samples at the faint end. We use the high-resolution cosmological zoom-in simulations of the 
\magpie{} project (MilkyWay-Alike Galaxies' Population Inventory and Environment), 
combined with the Durham semi-analytic galaxy formation model \galform{}, to obtain 
complete samples of ${\sim}100$ satellite galaxies per halo with stellar masses $M_\star > 100\Msun$ within 
$300\kpc$. We quantify the phase-space distributions of satellite galaxies using $c/a$, 
$h_{\rm rms}$, and orbital-pole opening angles. We find that the plane of 
satellites problem extends to faint satellites: 44.6 per cent of all satellite 
orbital poles lie within $36.87^\circ$ of the host halo minor axis, far exceeding 
the 20 per cent expected for isotropy, and rising to ${\sim}50$ per cent for 
$M_\star > 10^6\Msun$. The anisotropy is most pronounced among massive, 
late-accreted satellites and is largely driven by group infall associated with LMC-mass satellites: the 
satellites they bring in retain strongly planar configurations with $c/a$ as low 
as 0.1. The satellite plane is 
not a transient alignment of the brightest satellites; its direction becomes more 
stable as the sample grows, changing by less than $30^\circ$ over the last 
$4\gyrs$ and converging to the halo minor axis. Our results are consistent 
with the observed Milky Way satellite distribution once observational 
incompleteness is modelled, and provide falsifiable predictions for faint 
satellites that will be tested by upcoming surveys.
\end{abstract}



\section{Introduction}
\label{sec:introduction}

Observations have shown that the 11 classical satellite galaxies of the Milky 
Way (MW) follow coherent orbits within a thin, planar structure 
\citep{1976MNRAS.174..695L, 2005A&A...431..517K, 2012MNRAS.423.1109P}. 
The recent \textit{Gaia} DR2 and DR3 data releases have further reinforced 
this anisotropic distribution 
\citep{2018A&A...619A.103F, 2020MNRAS.491.3042P, 2022A&A...657A..54B}. 
Remarkably, this plane is nearly perpendicular to the MW's disc 
\citep{1982Obs...102..202L, 2007MNRAS.374...16L, 2016MNRAS.456..448P, 
2016MNRAS.460.3772S}. Similar satellite alignments have also been identified 
around nearby galaxies such as Andromeda 
\citep{2013ApJ...766..120C, 2013Natur.493...62I} and Centaurus~A 
\citep{2018Sci...359..534M}. However, cosmological simulations based on the 
standard \lcdm{} model suggest that such planar distributions should be 
extremely rare \citep{2015MNRAS.452.3838C, 2017MNRAS.466.3119A, 
2021A&A...645L...5M, 2021Galax...9...66P}. This discrepancy, known as the 
``plane of satellites problem,'' remains one of the key unresolved small-scale 
challenges to the \lcdm{} paradigm 
\citep{2015PNAS..11212249W, 2017ARA&A..55..343B}.

Astronomers have long been intrigued by the plane of satellites because no 
known mechanism allows satellites to dissipate enough orbital energy to form a 
stable, co-rotating planar structure \citep{2014MNRAS.438.2916B}. Given that 
the MW's satellites have completed only a few orbits around their host, their 
angular momentum should remain largely conserved \citep{2023NatAs...7..481S}. 
Various explanations have been proposed to account for this structure. While 
the host halo might seem to play a role, \citet{2019ApJ...875..105P} found no 
correlation between satellite planes and host halo properties. Some researchers 
suggest that satellites preferentially fall in along cosmic filaments 
\citep{2005ApJ...629..219Z, 2011MNRAS.411.1525L}, though 
\citet{2012MNRAS.424...80P} challenges this idea. Another hypothesis is that 
satellites were accreted in groups \citep{2008MNRAS.385.1365L}, supported by 
findings that 25--50\% of satellites in MW-like hosts were once part of a 
larger system \citep{2015ApJ...807...49W}. Simulations also indicate that the 
ambient shear field might contribute to satellite alignments but cannot fully 
explain thin planes \citep{2015MNRAS.452.1052L}. Additionally, studies have 
examined the anisotropy of satellite accretion 
\citep{2018MNRAS.476.1796S, 2021MNRAS.504.1379S}.

A key question is whether the satellite plane is a long-lived, rotationally 
supported structure or a transient alignment 
\citep{2014MNRAS.438.2916B, 2016MNRAS.460.3772S}. Recently, 
\citet{2023NatAs...7..481S} argued that the apparent anisotropy largely 
results from the radial alignment of the two most distant satellites, Leo~I 
and Leo~II, which is likely a coincidence. When accounting for this, the 
probability of the 11 classical satellites forming a plane increases to 
${\sim}2$\%, reducing the tension with \lcdm{}. However, their analysis only 
considered the brightest 11 satellites and did not examine fainter ones. If 
faint satellites share a similar planar distribution, their findings may not 
fully resolve the problem. Moreover, since satellite planes exist around other 
galaxies beyond the MW, their explanation does not address these broader 
observations. Recent work by \citet{Sawala_26} has shown that the 
two apparently conflicting pictures for satellite plane lifetimes---transient 
versus persistent---can be reconciled as two perspectives on the same 
phenomenon.

The key to resolving this question may lie in the faint satellite galaxies: 
do their orbits align with those of the brightest satellite galaxies? This 
knowledge can help determine whether the satellite galaxy disc is merely a 
fortuitous arrangement of bright satellites or whether there are underlying 
physical causes at play. In the former case, the plane of satellites could be 
a temporary coincidence that will dissipate over time. However, we currently 
have only a partial census of faint satellites in both observations and 
simulations. For observations, more than half of the predicted population of 
MW ultra-faint dwarfs awaits discovery due to projection effects, distance 
uncertainties, and the unavailability of proper motions 
\citep{2018MNRAS.479.2853N, 2008ApJ...688..277T, 2020MNRAS.493.2596F, 
2024ApJ...973...85N}. For simulations, artificial disruption due to limited 
resolution prevents the acquisition of complete samples of faint satellite 
galaxies \citep{2018MNRAS.475.4066V, 2021MNRAS.505...18E, 
2023MNRAS.521.3760S}. Attempts to achieve higher resolution in hydrodynamical 
simulations come at a prohibitive computational cost.

In this paper, we utilize the cosmological zoom-in \magpie{} simulation, which 
offers exceptional resolution for studying ${\sim}100$ satellite galaxies with a 
minimum stellar mass of $10^2\Msun$. This enables us to obtain complete 
faint satellite samples to investigate their phase-space distribution and to 
probe whether they conform to the distribution patterns observed in the 
brightest satellite galaxies. Our analysis begins with an examination of 
phase-space correlations among the top 11 satellite galaxies in our sample of 
four selected Milky Way analogues (M1--M4), corresponding to the MW's 
classical satellites. Subsequently, we analyse the spatial and kinematic 
distribution of ${\sim}100$ faint satellite galaxies and compare them to the top 
11 satellites. We conduct separate analyses to assess the relationship between 
orbital pole distribution and satellite mass, as well as infall time. 
Furthermore, we investigate the merging history of the satellites to explore 
the potential influence of a Large Magellanic Cloud (LMC)-mass satellite on the 
satellite plane. The connection between satellite planes and the cosmic web is also 
examined.

We organize this paper as follows. Section~\ref{sec:simulation_data} reviews 
the \magpie{} simulation and describes our sample selection; 
Section~\ref{sec:methods} introduces the metrics we use to measure spatial and 
kinematic correlations among satellite galaxies, followed by a demonstration of 
the phase-space distribution; Section~\ref{sec:results} presents our results 
on the dependence of the satellite plane on stellar mass, infall time, and 
group infall; Section~\ref{sec:discussion} discusses the implications of our 
findings; and we conclude with a summary in 
Section~\ref{sec:conclusions}.

\section{Simulation data}
\label{sec:simulation_data}

The \magpie{} project (which stands for MilkyWay-Alike Galaxies' Population Inventory and Environment) encompasses a suite of cosmological 
zoom-in hydrodynamical simulations of MW-mass haloes, fully described in 
Shao et al. (submitted to MNRAS; hereafter Paper~I)\nocite{Shao_25_MagpieI}. 
These simulations were conducted using a modified version of the \textsc{gadget} 
code, incorporating state-of-the-art smoothed particle hydrodynamics and 
\eagle{} subgrid models \citep{Schaye_15, Crain_15}. The project consists of 
MW-mass systems selected from the main \eagle{} simulation 
(\simRef) that closely resemble the observed MW satellite system. 
All haloes were simulated at Level~4 resolution, and selected haloes were 
also resimulated at the higher-resolution Level~3 for convergence studies 
(Paper~I). The 
Level~4 runs correspond to gas particle mass 
$m_{\rm gas} \approx 8.4 \times 10^4\Msunh$ and DM particle mass 
$m_{\rm DM} \approx 4.5 \times 10^5\Msunh$. Although Level~3 offers higher 
resolution, this work utilizes only the Level~4 results, which provide the 
appropriate balance between resolution and computational tractability for our 
analysis of faint satellite phase-space distributions. The Durham semi-analytic 
galaxy formation model, \galform{}, was applied to generate synthetic galaxies 
in our simulations \citep{Cole_00, Lacey_16}. To address potential 
under-estimation of tidal effects, post-processing was performed by accurately 
integrating the orbits of satellites and eliminating those that met the destruction criterion (where the tidal radius, $r_{\rm tidal}$, is smaller than the half stellar mass radius, $r_{\rm h}$), following the methodology described in Paper~I.

In this work, we analyse the \mrgas{} runs of four \magpie{} haloes, 
hereafter referred to as M1, M2, M3 and M4, selected from the larger 
\magpie{} suite because they exhibit a highly 
flattened and kinematically coherent distribution of satellite galaxies, with 
satellite planes oriented perpendicularly to their central galaxies, akin to 
the observed configuration of the MW satellite system. In particular, three out of the four systems contain an LMC-mass satellite galaxy within $300\kpc$ at 
$z=0$. The basic properties of the four runs are listed in 
Table~\ref{tab:sims}. Note that Paper~I presented only M1--M3, which have 
higher-resolution \hrgas{} counterparts used for convergence studies; the Level~3 resimulation of M4 is still in progress, 
and M4 was therefore not included in Paper~I. 
We select all satellite galaxies in the \galform{} simulations within 
a distance of $300\kpc$ from the central galaxies and with stellar mass 
$M_\star > 100\Msun$ at $z=0$.

Our four MW-analogue haloes host satellite galaxy populations ranging in stellar 
mass from $10^2\Msun$ to $10^9\Msun$. The total satellite galaxy 
populations are 89, 102, 106, and 95 in M1 to M4, respectively. By contrast, 
the corresponding hydrodynamical simulations resolve only 24, 30, 29, and 32 
satellites, respectively, demonstrating the critical advantage of the 
\galform{} semi-analytic approach for studying the faintest satellite 
populations. A detailed comparison of hydrodynamical and \galform{} results 
for both \mrgas{} and \hrgas{} simulations is presented in Paper~I, where we 
demonstrated good numerical convergence for the top 11 satellites. On average, 
10 of the top 11 satellite galaxies identified in \galform{} are also among 
the top 11 in the hydrodynamical simulation, and the stellar masses and 
positions of the matched satellites agree closely between the two descriptions 
(Paper~I), validating the reliability of our 
hybrid approach for the brightest satellites. Since the hydrodynamical 
simulations resolve only ${\sim}30$ satellites per halo, the \galform{} 
catalogues are essential for studying the plane of the faintest satellites, 
which form the majority of the satellite population.

\begin{table}
    \centering
    \caption{Basic properties of the four \magpie{} \mrgas{} runs analysed 
    in this work: virial mass $M_{\rm 200}$, virial radius $R_{\rm 200}$, 
    stellar mass of the central galaxy $M_\star$, and number of satellite 
    galaxies $N_{\rm sat}$ with $M_\star > 100\Msun$ within $300\kpc$ in 
    the \galform{} catalogues.
       }
    \label{tab:sims}
    \renewcommand{\arraystretch}{1.1}
    \setlength{\tabcolsep}{3pt}
    \footnotesize
    \begin{tabular}{lcccc}
        \hline\hline
        Label & $M_{\rm 200}$ & $R_{\rm 200}$ & $M_\star$ & $N_{\rm sat}$ \\
              & [$\Msun$] & [$\kpc$] & [$\Msun$] & \\
        \hline
        M1\_L4\_GAS & $0.813\times10^{12}$ & 196.7 & $1.107\times10^{10}$ & 89 \\
        M2\_L4\_GAS & $1.097\times10^{12}$ & 217.4 & $1.654\times10^{10}$ & 102 \\
        M3\_L4\_GAS & $1.362\times10^{12}$ & 233.7 & $2.447\times10^{10}$ & 106 \\
        M4\_L4\_GAS & $0.940\times10^{12}$ & 206.5 & $1.601\times10^{10}$ & 95 \\
        \hline\hline
    \end{tabular}
    \renewcommand{\arraystretch}{1.0}
\end{table}

\begin{figure}
    \includegraphics[width=\columnwidth]{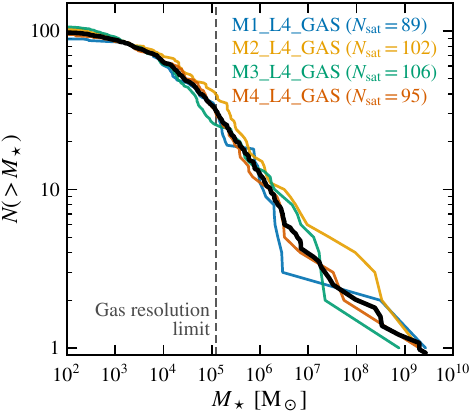}
    \caption{Stacked satellite stellar mass function of the \galform{} 
    catalogues of the four \magpie{} MW-analogue haloes analysed in this work, 
    M1--M4 (black solid 
    line). The coloured lines show the \galform{} satellite stellar mass 
    function of each individual halo. 
    }
    \label{fig:smf}
\end{figure}

The stacked cumulative satellite stellar mass function for our four \magpie{} haloes is shown in Fig.~\ref{fig:smf}. The \galform{} model extends the 
satellite census well below the resolution limit of the hydrodynamical 
simulations, enabling a complete sample down to $M_\star = 100\Msun$. The 
mass functions rise steeply towards the faint end and exhibit a broadly 
similar shape across all four haloes, suggesting that the physical processes 
governing satellite formation and survival operate similarly across our 
selected systems.

\section{Methods}
\label{sec:methods}

In this section, we present the metrics used to measure the phase-space 
correlations of satellite galaxies. For spatial position correlations, we 
calculate the minor-to-major axis ratio ($c/a$) and the root-mean-square (RMS) 
height ($h_{\rm rms}$; Section~\ref{sec:spatial_correlation}). For kinematic 
correlations, we compute the opening angle $\alpha_N$ and plot the Aitoff 
projection of satellite orbital poles (Section~\ref{sec:kinematic_correlation}).

\subsection{Spatial correlation measurement}
\label{sec:spatial_correlation}

We adopt two complementary methods to quantitatively describe the thickness 
of the plane of satellites: the minor-to-major axis ratio ($c/a$) and the 
root-mean-square height ($h_{\rm rms}$).

To obtain $c/a$, we first compute the mass tensor (also known as the inertia 
tensor) as:
\begin{equation}
    I_{ij} \equiv \sum_{k=1}^{N} x_{k,i}\, x_{k,j},
    \label{eq:mass_tensor}
\end{equation}
where the sum is over the $N=11$ most massive satellite galaxies (analogous 
to the classical 11 MW satellites). The quantity $x_{k,i}$ denotes the $i$-th 
component ($i = 1, 2, 3$) of the position vector of satellite $k$ relative to 
the central galaxy. The shape and orientation are determined by the 
eigenvalues, $\lambda_i$ ($\lambda_1 > \lambda_2 > \lambda_3$), and the 
eigenvectors, $\hat{e}_i$, of the mass tensor. The major, intermediate, and 
minor axes of the corresponding ellipsoid are given by $a = \sqrt{\lambda_1}$, 
$b = \sqrt{\lambda_2}$, and $c = \sqrt{\lambda_3}$, respectively. We refer to 
$c/a$ as an indicator of the thickness of the satellite system and to 
$\hat{e}_3$ as the direction of the minor axis.

An alternative but related measure is the \textit{reduced} inertia tensor, 
in which the contribution of each satellite is weighted by the inverse square 
of its distance from the centre,
\begin{equation}
    \tilde{I}_{ij} \equiv \sum_{k=1}^{N} \frac{x_{k,i}\, x_{k,j}}{r_k^2},
    \label{eq:reduced_tensor}
\end{equation}
where $r_k^2 = \sum_{i=1}^{3} x_{k,i}^2$ is the squared distance of satellite 
$k$ from the central galaxy. This weighting is equivalent to projecting the 
galaxy positions onto the surface of a unit sphere. The reduced axial ratios 
are obtained from the eigenvalues of $\tilde{I}_{ij}$ in the same way as for 
the standard inertia tensor (Eq.~\ref{eq:mass_tensor}). Both the standard axial ratio $c/a$ and its reduced counterpart serve 
as indicators of spatial anisotropy, though they differ in how galaxies are 
weighted. While $c/a$ reflects the full three-dimensional shape, reduced 
$(c/a)$ isolates the angular anisotropy, excluding the influence of the radial 
distribution. In both cases, lower values signify stronger anisotropy---for 
instance, a perfect sphere yields $c/a = 1$, while an infinitely thin disc 
results in $c/a = 0$. For systems with a small number of galaxies (small $N$), 
the expected values of both $c/a$ and reduced $(c/a)$ tend to be lower than 
the true underlying values, a bias that must be accounted for when comparing 
with observations.

The RMS height, $h_{\rm rms}$, provides an independent measure of the plane 
thickness, defined as:
\begin{equation}
    h_{\rm rms} = \sqrt{\frac{\sum_{i=1}^{N} \left(\hat{n} \cdot \vec{x}_i\right)^2}{N}},
    \label{eq:rms_height}
\end{equation}
where $\hat{n}$ is the unit vector (chosen from $10^4$ randomly generated 
directions) that minimizes $h_{\rm rms}$, and $\vec{x}_i$ is the position 
vector of the $i$-th satellite relative to the central galaxy. As before, the 
summation is over the $N=11$ most massive satellites. The quantities $c/a$ and 
$h_{\rm rms}$ together characterize the spatial alignment of the satellite 
plane.

\begin{figure*}
    \includegraphics[width=0.95\textwidth]{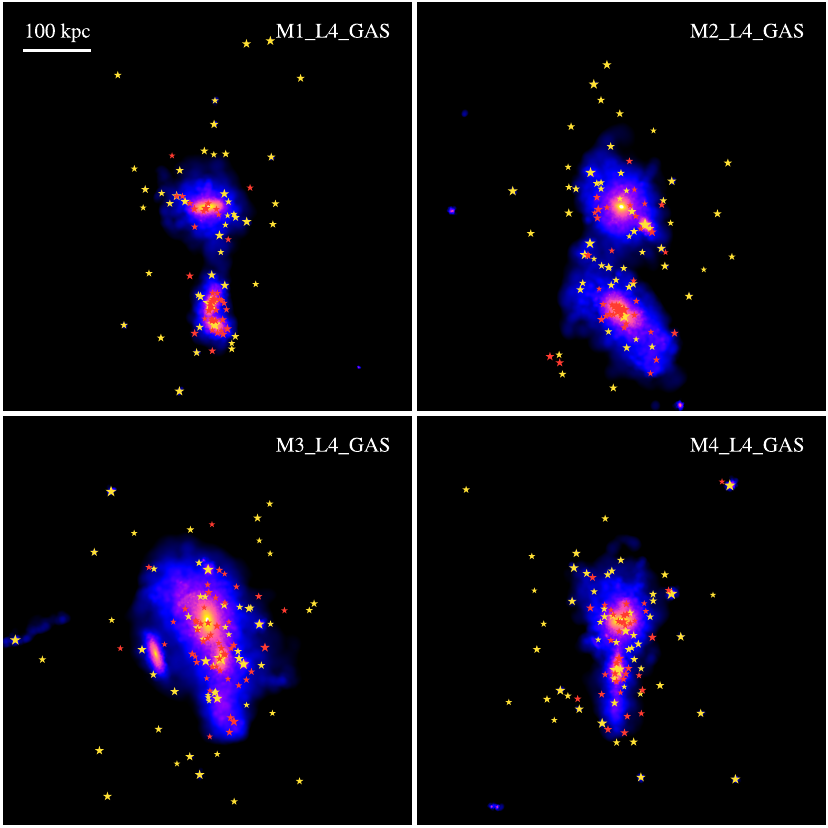}
    \caption{Edge-on view of the stellar distribution (colour-coded by density) 
    and satellite galaxies (star symbols) of the four MW-analogues at $z=0$. Each image is rotated such that the minor axis of the satellite distribution lies along the $y$-axis, so that the plane of satellites ($y = 0$) is seen exactly edge-on and appears vertical.  The central galaxy is 
    located at the origin; the LMC and SMC analogues are visible as the most 
    massive satellites. Red symbols indicate orphan galaxies (satellites whose subhaloes have been disrupted below the detection threshold). The faint satellite galaxies 
    (small symbols) are distributed along the same planar structure as the 
    brightest satellites. } 
    \label{fig:spatial_distribution}
\end{figure*}

The spatial distribution of satellite galaxies in the four simulations, viewed edge-on to the satellite plane, is illustrated in Fig.~\ref{fig:spatial_distribution}. All satellites with $M_\star > 100\,{\rm M}_\odot$ within 300\,kpc are shown (89, 102, 106 and 95 in M1--M4). Each image has been rotated such that the $c/a$ minor axis of all the satellites shown coincides with the $y$-axis. It is evident that both the bright and faint satellite galaxies 
are distributed in a relatively flat configuration piercing through the 
central galaxy disc. Remarkably, the faint satellites---denoted by the smaller 
pentagrams---also align in the $y=0$ plane, following the same distribution 
as the brightest satellites. This visual impression suggests that the 
anisotropy of the satellite system extends well beyond the classical 11 
satellites to the ultra-faint regime.

\subsection{Kinematic correlation measurement}
\label{sec:kinematic_correlation}

Satellite galaxies that lie in a common plane are more likely to have 
coherent orbits. For the MW's classical satellites, 
\citet{2005A&A...431..517K, 2012MNRAS.423.1109P, 2018MNRAS.476.1796S} found 
that 8 of the 11 classical satellites orbit within a very small opening angle. 
Following the method of \citet{2019MNRAS.488.1166S}, we define $\alpha_N$ as 
the opening angle encompassing the $N$ most co-rotating satellite galaxies.
This is computed by finding the minimum of $\Delta_{ij}$, defined as:
\begin{equation}
    \Delta_{ij} = \arccos\left(\left|\hat{\boldsymbol{n}}_i \cdot \hat{\boldsymbol{L}}_j\right|\right),
    \label{eq:opening_angle}
\end{equation}
where $\hat{\boldsymbol{n}}_i$ is a candidate direction for the orbital pole 
and $\hat{\boldsymbol{L}}_j$ is the specific angular momentum vector of 
satellite $j$.

For the top 11 satellites, we evenly sprinkle $10^4$ points on the spherical 
surface to generate candidate directions $\hat{\boldsymbol{n}}_i$. For each 
direction, we calculate and sort the angles $\Delta_{ij}$ between the angular 
momentum vectors $\boldsymbol{L}_j$ of the $N=11$ satellites and this 
direction, and record the 8th smallest angle. We then define $\alpha_8$ as the 
minimum of this quantity over all trial directions, and the corresponding 
direction as the $\alpha_8$ axis. The choice of the 8th pole is motivated by 
the observation that the MW has 8 satellite galaxies with angular momentum 
vectors within a very small opening angle \citep{2018A&A...619A.103F}.

For the full satellite samples, we extend this calculation to determine 
$\alpha_{50}$ (and similarly $\alpha_{30}$). For each randomly selected 
direction $\hat{\boldsymbol{n}}_i$, we calculate the angles between the angular 
momentum vectors of all satellite galaxies and this direction. We then 
identify the smallest opening angle that encompasses the angular momentum of 
50\% of the satellites. This smallest opening angle is $\alpha_{50}$, and the 
corresponding direction is $\hat{\boldsymbol{n}}_{50}$.

\begin{figure*}
    \includegraphics[width=\textwidth]{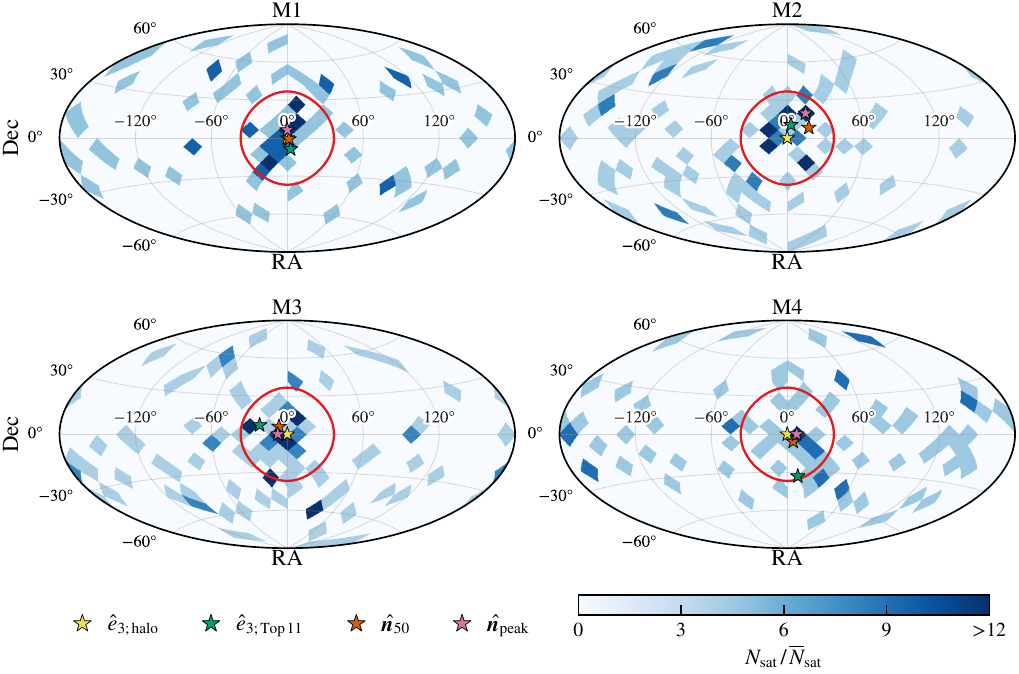}
    \caption{Density map of the Aitoff projection of the orbital poles of 
    satellite galaxies in the M1--M4 \galform{} catalogues. The 
    colour scale is the same for all panels and shows the number of satellites 
    in \healpix{} pixels normalized by the mean expectation for an isotropic 
    distribution. The red circle corresponds to an opening angle of 
    $36.87^{\circ}$ (equivalent to 10\% of the celestial sphere). The bottom 
    legend indicates the various axes: $\hat{e}_{3;{\rm halo}}$ (the host halo 
    minor axis), $\hat{e}_{3;{\rm Top\,11}}$ (the minor axis of the top 11 
    satellites), $\hat{\boldsymbol{n}}_{50}$ (the direction enclosing 50\% of 
    satellite orbital poles), and $\hat{\boldsymbol{n}}_{\rm peak}$ (the pixel 
    with the highest clustering of orbital poles).}
         
    \label{fig:stack_aitoff}
\end{figure*}

\begin{table*}
\centering
\resizebox{\textwidth}{!}{%
\renewcommand{\arraystretch}{1.1}
\begin{tabular}{lcccccccc}
\hline\hline
Label & Top 11 $c/a$ & Top 11 $h_{\rm rms}$ [kpc] & $\alpha_8$ [$^{\circ}$] & 
$\alpha_{30}$ [$^{\circ}$] & $\alpha_{50}$ [$^{\circ}$] & 
$\theta\langle\hat{e}_{3;{\rm Top\,11}}, \hat{e}_{3;{\rm halo}}\rangle$ & 
$\theta\langle\hat{\boldsymbol{n}}_{50}, \hat{e}_{3;{\rm halo}}\rangle$ & 
Co-rotating fraction [\%] \\
\hline
M1 & 0.237 & 38.48 & 37.25 & 18.68 & 32.64 & 9.11 & 8.09 & 50.59 \\
M2 & 0.433 & 54.48 & 40.63 & 26.01 & 41.70 & 10.86 & 14.20 & 43.43 \\
M3 & 0.701 & 87.04 & 43.85 & 20.70 & 41.60 & 23.42 & 15.32 & 39.56 \\
M4 & 0.618 & 82.72 & 35.97 & 24.17 & 38.39 & 34.24 & 27.67 & 44.71 \\
\hline
Milky Way & 0.182 & 20.12 & 28.35 & --- & --- & --- & --- & --- \\
\hline\hline
\end{tabular}%
}
\renewcommand{\arraystretch}{1.0}
\caption{Main properties of satellite systems in the \magpie{} simulations; 
all values are measured from the \galform{} catalogues of the \mrgas{} runs. 
Column~1: simulation label; Column~2: minor-to-major axis ratio of the top 
11 satellites; Column~3: RMS height of the top 11 satellites; Column~4: 
opening angle enclosing 8 co-rotating satellites; Column~5: opening angle 
enclosing 30\% of all satellites; Column~6: opening angle enclosing 50\% of 
all satellites; Column~7: angle between the top 11 minor axis and the host 
halo minor axis; Column~8: angle between $\hat{\boldsymbol{n}}_{50}$ and the 
host halo minor axis; Column~9: fraction of co-rotating satellites. The MW 
values are from \citet{2020AJ....160..124M, 2022A&A...657A..54B}.}
\label{tab:satellite_properties}
\end{table*}

To determine whether the satellite galaxies of M1--M4 lie in a common plane 
like the MW's, we compute $c/a$ and $\alpha_8$ for the top 11 satellites in 
each simulation. The results are displayed in 
Table~\ref{tab:satellite_properties}. Additionally, we calculate 
the angles between the $c/a$ minor axis and the $\alpha_8$ axis to test 
whether the satellites are spatially located and kinematically orbiting within 
the same plane. The MW top 11 classical satellite data, compiled from the 
combination of \textit{Gaia} EDR3 and DR3 
\citep{2019MNRAS.486.2679R, 2020AJ....160..124M, 2022A&A...657A..54B}, are 
shown in the last row for comparison.

We find that in the M1 simulation, the top 11 satellites have $c/a \approx 0.24$ 
and $\alpha_8 = 37.25^{\circ}$, with the spatial $c/a$ minor axis closely 
aligned with the $\alpha_8$ axis. This indicates that the top 11 satellite 
galaxies in M1 coherently orbit the central galaxy within a spatially thin 
plane, in a manner similar to the MW. The other three haloes (M2--M4) show 
somewhat thicker configurations (higher $c/a$ and $h_{\rm rms}$), but still 
exhibit significant anisotropy compared to random expectations. These results 
establish that our selected MW analogues reproduce the key features of the MW 
satellite plane, providing a solid foundation for studying the fainter 
satellite populations.

Combining the results of spatial and kinematic distributions, we conclude that 
faint satellite galaxies are also highly anisotropic: their orbital poles are 
clustered close to the rotation direction of the top 11 satellites. We explore 
the physical origin of this anisotropy in the following sections.

\section{Results}
\label{sec:results}

In this section, we investigate the dependence of the orbital pole 
distribution on satellite properties. We examine the alignment of satellite 
orbital poles with the dark matter halo (Section~\ref{sec:orbital_poles}), 
the dependence on stellar mass (Section~\ref{sec:mass_dependence}), infall 
time (Section~\ref{sec:infall_time}), and group infall 
(Section~\ref{sec:group_infall}).

\subsection{Orbital pole distribution and alignment with the dark matter halo}
\label{sec:orbital_poles}

To analyse the angular momentum distribution of our full satellite samples, 
we use an Aitoff projection of the orbital poles. Specifically, we adopt the 
Hierarchical Equal Area isoLatitude Pixelization (\healpix{}) scheme to divide 
the spherical surface into 432 equal-area pixels \citep{2005ApJ...622..759G}. 
We project the orbital poles of the satellite galaxies in the M1--M4 \galform{} catalogues onto these pixels, normalize by the expected number 
from an isotropic distribution, and represent the resulting ratio by colour. 
As shown in Fig.~\ref{fig:stack_aitoff}, darker blue indicates a higher 
concentration of orbital poles in that region.

Previous studies \citep{2018MNRAS.476.1796S} suggest that satellite orbital 
poles tend to align with the dark matter halo minor axis. To explore this, we 
perform a coordinate transformation such that the halo's minor axis, denoted 
$\hat{e}_{3;{\rm halo}}$, is centred at $(0^{\circ}, 0^{\circ})$ in our 
projection map. The halo minor axis is determined using all dark matter 
particles within $R_{\rm 200}$---the radius within which the mean density 
is 200 times the critical density of the Universe. Note that for the MW, the dark matter halo is 
found to be twisted, with the minor axis changing direction with radius 
\citep{2021MNRAS.504.6033S}; here we adopt a single reference axis measured 
within $R_{\rm 200}$.

The red circle in the centre of each panel represents an opening angle of 
$36.87^{\circ}$ (equivalent to 10\% of the celestial sphere). Following 
\citet{2018A&A...619A.103F}, MW satellites with orbital poles enclosed within 
this angle are considered to be co-orbiting within the plane. The orbital 
pole distribution in our sample shows a striking concentration around the 
halo's minor axis at $(0^{\circ}, 0^{\circ})$, highlighting the highly 
anisotropic nature of faint satellite dynamics in MW-analogue haloes. This 
alignment is present in all four haloes, though the degree of clustering 
varies, with M1 and M2 showing particularly strong concentrations.

We mark several key axes in the bottom legend of 
Fig.~\ref{fig:stack_aitoff}. The peak axis, $\hat{\boldsymbol{n}}_{\rm peak}$, 
represents the pixel with the highest clustering of orbital poles. The 
$\hat{\boldsymbol{n}}_{50}$ axis corresponds to the direction enclosing 50\% 
of satellite orbital poles. Typically, $\hat{\boldsymbol{n}}_{\rm peak}$ 
aligns well with both $\hat{\boldsymbol{n}}_{50}$ and 
$\hat{e}_{3;{\rm Top\,11}}$, suggesting that the overall satellite sample 
follows a similar distribution to the top 11 satellites. All three axes are 
generally aligned with $\hat{e}_{3;{\rm halo}}$, and most lie within the red 
circle (except for $\hat{e}_{3;{\rm Top\,11}}$ in M4, which lies near the 
boundary). This reflects the strong clustering of satellite orbital poles and 
highlights their connection to the underlying dark matter structure. 
Importantly, this result demonstrates that the plane-of-satellites problem 
remains significant even when ultra-faint satellites are included.

\subsection{The dependence of the plane of satellites on satellite properties}
\label{sec:satellite_properties}

\subsubsection{Stellar mass dependence}
\label{sec:mass_dependence}

As demonstrated in the previous section, faint satellites exhibit strong 
kinematic anisotropy, co-rotating within the plane of satellites. To 
investigate how this anisotropy depends on satellite mass, we split the full 
sample of satellites in the four simulations into five bins according to 
their stellar mass at $z=0$: $M_\star > 10^2\Msun$, 
$> 10^3\Msun$, $> 10^4\Msun$, $> 10^5\Msun$, and 
$> 10^6\Msun$. We then calculate the misalignment angle between the 
satellites' orbital poles in each mass bin and the halo minor axis at $z=0$.

\begin{figure}
    \includegraphics[width=\columnwidth]{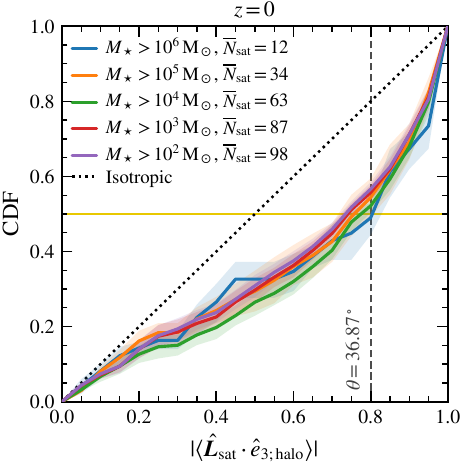}
    \caption{Cumulative distribution function (CDF) of the misalignment angle 
    between the angular momentum vectors of satellite galaxies in the M1--M4 
    \galform{} catalogues and the host dark matter halo minor axis. 
    The solid coloured lines denote the dependence of the alignment strength 
    on the stellar mass of the satellite galaxies. The shaded regions 
    illustrate the respective scatter calculated via bootstrap resampling. The 
    dotted line corresponds to the CDF of a uniform distribution. The yellow horizontal line marks a cumulative fraction of 0.5, i.e.\ the median of 
each distribution. The vertical dashed line marks $|\cos\theta| = 0.8$ ($\theta = 36.87^\circ$).}
         
    \label{fig:stack_L_CDF}
\end{figure}

The cumulative distribution function (CDF) of the misalignment angles is 
shown in Fig.~\ref{fig:stack_L_CDF}. We take the absolute value of the scalar 
product because we do not distinguish between co- and counter-rotating in the 
same plane. The halo minor axis serves as our reference axis because 
Fig.~\ref{fig:stack_aitoff} demonstrates that satellite galaxies align with 
this direction. The $36.87^{\circ}$ threshold ($|\cos\theta| = 0.8$) defines two antipodal caps that together cover 20\% of the celestial sphere.

At this reference angle, the orbital pole alignment is strongest among the 
most massive satellites and gradually weakens as we consider fainter 
satellites. However, even the faintest satellites show a clear alignment signal 
that is distinguished from the uniform distribution. In the entire sample, 
$44.6$\% of the satellites' orbital poles are clustered within 
$36.87^{\circ}$ of the halo minor axis (without distinguishing co-rotating 
from counter-rotating), substantially higher than the 20\% expected from a 
uniform distribution. This fraction increases when we restrict the sample to 
more massive satellite galaxies, reaching ${\sim}50$\% for 
$M_\star > 10^6\Msun$. This demonstrates that the orbital poles of faint 
satellite galaxies are not uniformly distributed but are highly anisotropic, 
with more massive satellites exhibiting stronger alignment.

\subsubsection{Dependence on infall time}
\label{sec:infall_time}

We next investigate how the angular momentum distribution of satellite 
galaxies evolves to its present anisotropy. Does the distribution of orbital 
poles correlate with infall time? To address this, we trace the progenitors 
of satellite galaxies to the time they crossed $R_{\rm 200}$ of the host halo, 
defining this as the infall time. If satellites cross the virial radius 
multiple times, the last crossing time is adopted as the infall time.

\begin{figure}
    \includegraphics[width=\columnwidth]{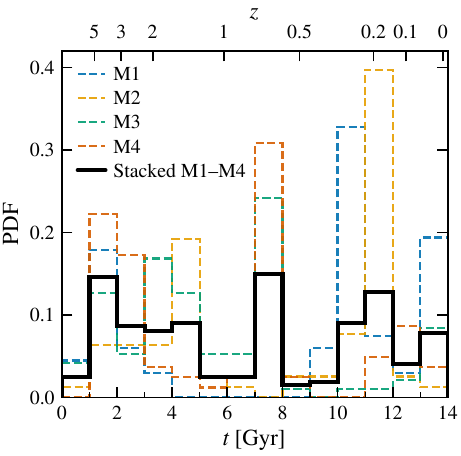}
    \caption{Distribution of satellite infall times in the \magpie{} 
    simulations. We stack all M1--M4 simulation data together. Infall refers 
    to the last time a satellite galaxy falls within $R_{\rm 200}$. The 
    distribution is clearly bimodal, with peaks corresponding to early 
    accretion ($z_{\rm infall} > 1$) and late accretion ($z_{\rm infall} < 1$).}
         
    \label{fig:infall_time_pdf}
\end{figure}

The probability distribution of satellite infall times is shown in 
Fig.~\ref{fig:infall_time_pdf}. The distribution is bimodal, which can be 
split into early infall ($z_{\rm infall} > 1$) and late infall 
($z_{\rm infall} < 1$). The peak at early times exists because many satellite 
galaxies formed inside the host halo. The peak at later times is primarily due 
to group accretion associated with LMC- or SMC-mass satellites, as we discuss 
in Section~\ref{sec:group_infall}.

\begin{figure}
    \includegraphics[width=\columnwidth]{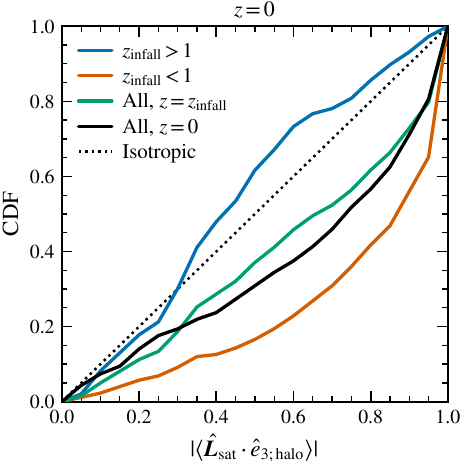}
    \caption{CDF of the misalignment angle between the orbital poles of 
    satellite galaxies at different infall times and the halo minor axis at 
    $z=0$. We stack all M1--M4 simulation data together. The blue and orange lines show satellites that fell in at $z_{\rm infall} > 1$ and $z_{\rm infall} < 1$, using their orbital poles at infall. Satellites that formed inside the host halo 
    (assigned an infall redshift $z>3$) are excluded. `All, $z = z_{\rm infall}$' and `All, $z = 0$' show all satellites, with orbital poles measured at infall and at $z = 0$, respectively. The dotted line corresponds to the CDF of a uniform 
    distribution.}
         
    \label{fig:infall_time_dependence}
\end{figure}

After obtaining the infall times, we calculate the misalignment angle between 
the satellites' angular momentum at infall and the halo minor axis 
($\hat{e}_{3;{\rm halo}}$) at $z=0$. The results are illustrated in 
Fig.~\ref{fig:infall_time_dependence}. Satellites that formed inside the 
host halo (assigned an infall redshift $z>3$) are excluded from this analysis. It is clear that 
galaxies with later infall times are more anisotropic, whereas galaxies with 
earlier infall times are more isotropic. This pattern can be attributed to the 
LMC- and SMC-mass satellites, which fell in relatively recently and brought with them a large 
number of co-rotating satellite galaxies. According to the hierarchical 
clustering paradigm \citep{1991ApJ...379...52W}, less massive galaxies form 
earlier and merge to form more massive systems later. The correlation between 
late infall, higher mass, and stronger anisotropy is consistent with the 
conclusions drawn in the previous section on mass dependence.

\subsubsection{Dependence on group infall}
\label{sec:group_infall}

Accretion of galaxy groups is widely recognized as an essential mechanism for 
understanding the formation of planes of satellites 
\citep{2008MNRAS.385.1365L, 2013MNRAS.429.1502W, 2018MNRAS.476.1796S}. 
\citet{2021MNRAS.504.1379S} demonstrated through FIRE simulations that 
MW-like planar structures are significantly more frequent in systems that 
have an LMC-mass satellite approaching its initial pericentre. Satellites that fell in 
together share similar orbital information and thus have correlated orbital 
poles. \citet{2016MNRAS.461.2212J} deduced that around half of the DES 
satellites fell in with the LMC and that as much as 30\% of all MW satellites 
could have been brought by the LMC. Recent work by \citet{2024A&A...685A.111T} 
has shown that the co-orbiting MW on-plane satellites are all currently 
moving towards the pericentres of their orbits, having performed their 
apocentres ${\sim}1$~Gyr ago. This striking similarity in orbital phases 
suggests a common group accretion origin.

\begin{figure}
    \includegraphics[width=\columnwidth]{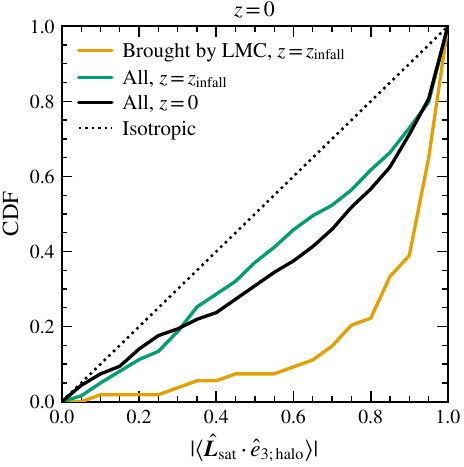}
    \caption{CDF of the misalignment angle between the orbital poles of 
    satellite galaxies brought in by the LMC-mass satellite at infall and the 
halo minor axis at $z=0$. `Brought by LMC, $z = z_{\rm infall}$' shows the satellites brought in by the LMC analogue, with orbital poles measured at infall, stacked over M1, M2 and M4 (M3 is excluded, see Section 4.2.3). `All, $z = z_{\rm infall}$' and `All, $z = 0$' show all satellites of the four simulations, with orbital poles measured at infall and at $z = 0$, respectively. The dotted line 
    corresponds to the CDF of a uniform distribution.}
         
    \label{fig:lmc_influence}
\end{figure}

Since we have the full sample of satellite galaxies, we can directly study 
the effect of group infall on the plane of satellites. We identify all 
satellite galaxies that were part of the same friends-of-friends (FOF) group 
as the LMC-mass satellite just before their entry into the central halo, referring to them 
as `brought by LMC'. It is worth noting that the LMC-mass galaxy in 
M3 is located at about $365\kpc$ from the host centre, outside our 300\,kpc sample; thus we 
only consider M1, M2 and M4 simulations for this analysis. The stellar 
masses of the LMC analogues in the three relevant simulations are 
$2.70 \times 10^9\Msun$, $2.01 \times 10^9\Msun$, and 
$2.00 \times 10^9\Msun$, respectively. The numbers of satellites brought 
in by the LMC-mass satellite in each case are 6, 24 and 13.

We calculate the $c/a$ ratio of these satellite systems associated with the 
LMC-mass satellites at $z=0$, obtaining values of 0.098, 0.236 and 0.275 for M1, M2 and M4, respectively. The corresponding reduced $c/a$ values are 0.114, 0.219 and 0.466.
  These 
values deviate significantly from those expected for an isotropic 
distribution, indicating that satellites brought in by the LMC-mass satellite retain a 
strongly planar configuration. We then measure the misalignment angle between 
the orbital poles of these satellites at their infall time and the central 
halo minor axis at $z=0$, as illustrated in 
Fig.~\ref{fig:lmc_influence}.

By comparing the satellite samples brought by the LMC-mass satellite at infall 
with the entire sample at infall, we observe a significant strengthening of 
co-planarity associated with the LMC-mass satellite group. This indicates that the formation 
of the satellite plane is largely attributable to the satellite galaxies 
brought in by the LMC-mass satellite. Comparing the whole satellite sample at infall time 
and at $z=0$, we find that the anisotropy of the satellites is slightly 
enhanced after infall, likely due to tidal torques from the host halo. For 
satellite galaxies, group infall has a more dominant effect on anisotropy 
than the tidal effects of the host galaxy alone. This result aligns with the 
findings of \citet{2024MNRAS.527..437V}, who showed that the LMC could have 
brought 4--6 additional galaxies that have been lost after a first pericentre 
passage, and that four of the classical MW dwarfs (Carina, Draco, Fornax, and 
Ursa Minor) each have a ${\sim}50$\% probability of once belonging to the 
Magellanic system.

\subsection{Comparison to observations and the origin of the plane of satellites}
\label{sec:obs_comparison}

\begin{figure}
    \includegraphics[width=\columnwidth]{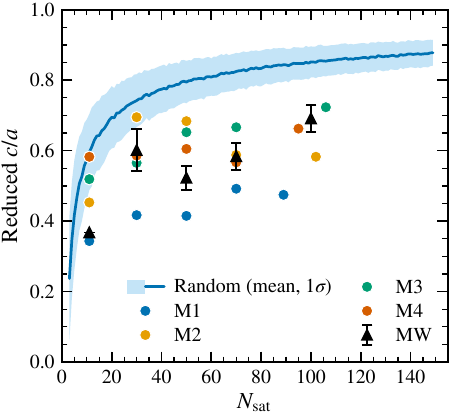}
    \caption{The reduced $c/a$ of the plane of satellites as a function of 
    the number of satellites with decreasing stellar mass. The values for the 
    observed MW satellites are shown as triangles, with error bars calculated 
    according to the sky incompleteness. The catalogue of MW satellites is from 
    \citet{2020AJ....160..124M}. The blue line and shaded region show the 
    mean and $1\sigma$ scatter from 2000 random realizations of isotropically 
    distributed satellites. }
    \label{fig:reduced_c_a}
\end{figure}

\begin{figure}
    \includegraphics[width=\columnwidth]{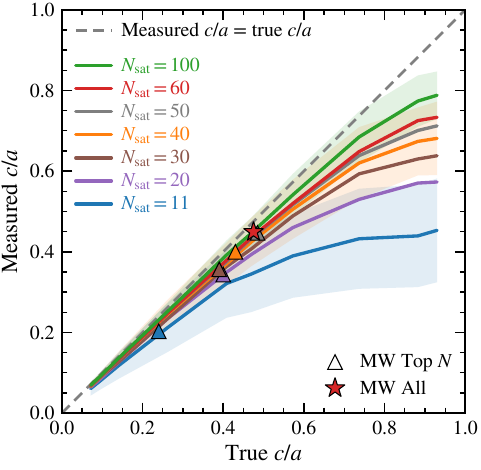}
    \caption{Comparison of measured $c/a$ and true $c/a$ for mock satellite 
    distributions generated from an ellipsoidal model with varying flattening 
    parameters. Different colours correspond to different sample sizes 
    ($N_{\rm sat} = 11$, 20, 30, 40, 50, 60 and 100, as labelled on the right). Lines and shaded regions show the mean and standard deviation over 10\,000 realizations. The grey dashed line marks measured $c/a$ = true $c/a$. The values for the observed top 
    $N$ most massive MW satellites are shown as triangles coloured by $N$, and the star shows all 59 MW satellites. The catalogue of MW 
    satellites is from \citet{2020AJ....160..124M}.}
    \label{fig:measured_vs_true_ca}
\end{figure}

The question of whether the satellite plane is merely a temporary coincidence 
is highly debated. \citet{2023NatAs...7..481S} suggested that the plane's 
direction will change significantly due to the departure of two distant 
satellites (Leo~I and Leo~II), leading to a dissolution timescale of 
${\sim}1$~Gyr. Quantitatively, the $c/a$ ratio would increase to a value 
consistent with \lcdm{} expectations. However, their analysis is based on 
only 11 classical satellite galaxies, resulting in substantial statistical 
uncertainty for the derived $c/a$ and its minor axis direction. A minor 
alteration in the orbital trajectories of one or two satellites could greatly 
affect the $c/a$ value and the calculated plane direction. The $\alpha_8$ 
axis faces similar issues. To mitigate this uncertainty, larger satellite 
samples should be employed.

The reduced $c/a$ for the top 11, 30, 50, 70, and all satellites in our four MW-analogue systems is illustrated in Fig.~\ref{fig:reduced_c_a}. We randomly place 
$N$ points within a $300\kpc$ radius and calculate the corresponding 
reduced $c/a$, repeating this 2000 times to obtain the mean and standard 
error for an isotropic distribution (blue line and shaded region). As 
depicted, the reduced $c/a$ for the simulated satellites remains low as the 
number of satellites increases, significantly below the expectation for an 
isotropic distribution.

To compare with observations, we compute the reduced $c/a$ for MW satellite 
galaxies using the catalogue from \citet{2020AJ....160..124M}. To account for 
the incompleteness of the observed MW satellite galaxy sample, we adopt the 
corrected population model from \citet{2018MNRAS.479.2853N}. For example, 
while 30 satellites are predicted to have $M_V < -4.70$, only 22 are 
observed. We randomly add the 8 undetected satellites to estimate the upper 
limit on reduced $c/a$, shown in the error bars of 
Fig.~\ref{fig:reduced_c_a}. Even as an upper limit, the observed reduced 
$c/a$ lies well below the $1\sigma$ region of the random distribution, 
indicating strong anisotropy and the enduring presence of satellite planes 
when fainter satellites are included.

Some may question whether the reduced $c/a$ values derived from a few dozen 
observed satellites can reliably reflect the intrinsic spatial distribution. 
To assess the impact of sample size on the accuracy of measured $c/a$, we 
perform a controlled experiment using mock satellite distributions. We 
generate satellites with varying numbers ($N_{\rm sat} = 11$, 20, 30, 40, 50, 60 and 100)
following an ellipsoidal model:
\begin{equation}
    x^2 + y^2 + {f_{\rm squash}^2}z^2 \leq 1,
    \label{eq:squash}
\end{equation}
where the flattening parameter $f_{\rm squash}$ controls the intrinsic axis 
ratio, with true $c/a = 1/f_{\rm squash}$. The radial distribution of each 
satellite is drawn from \citet{2018MNRAS.479.2853N}. We test a range of 
squash factors ($f_{\rm squash} = 1.0$ to 10) and calculate the measured 
$c/a$ from the generated coordinates, repeating each case 10,000 times to 
obtain the mean and standard deviation. The results are presented in 
Fig.~\ref{fig:measured_vs_true_ca}.

As expected, the measured $c/a$ systematically underestimates the true value 
but approaches it as $N_{\rm sat}$ increases. We also plot the measured $c/a$ for the top 11, 20, 30, 40 and 50 observed satellites as triangles, and for all 59 observed satellites as a star. For the 
top 11, the implied true $c/a \approx 0.25$ ($f_{\rm squash} \approx 4$), 
indicating significant flattening. For the top 30 and 50 satellites, the 
inferred intrinsic $c/a \approx 0.45$ ($f_{\rm squash} \approx 2$--$2.5$), 
suggesting that the full satellite population follows a moderately flattened 
distribution. Notably, the measured $c/a$ for the complete sample of 59 
observed satellites is $0.448$, almost identical to the result for the top 
50 ($0.447$), reinforcing the conclusion that the MW satellite system 
remains significantly anisotropic even when more satellites are included.

\subsection{Evolution of the satellite plane}
\label{sec:plane_evolution}

\begin{figure*}
    \includegraphics[width=\textwidth]{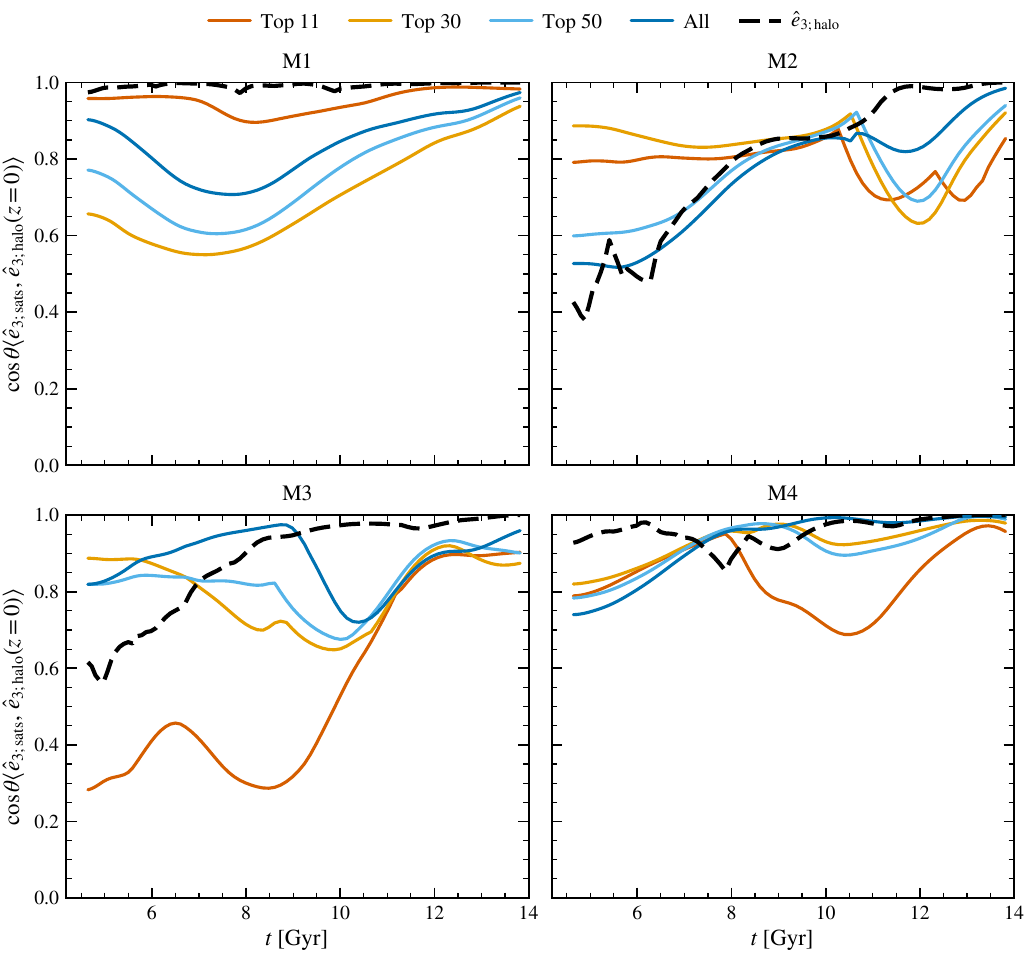}
    \caption{Evolution of the direction of the satellite plane calculated 
    with different numbers of satellites. Satellites are ranked by stellar mass at $z = 0$. We show the cosine of the angle between the minor axis of the satellite distribution at each time and the host halo minor axis at $z = 0$. The black dashed line shows the cosine of the angle between the host halo minor axis at each time and at $z = 0$.}
        
    \label{fig:ca_axis_evolution}
\end{figure*}

\begin{figure*}
    \includegraphics[width=\textwidth]{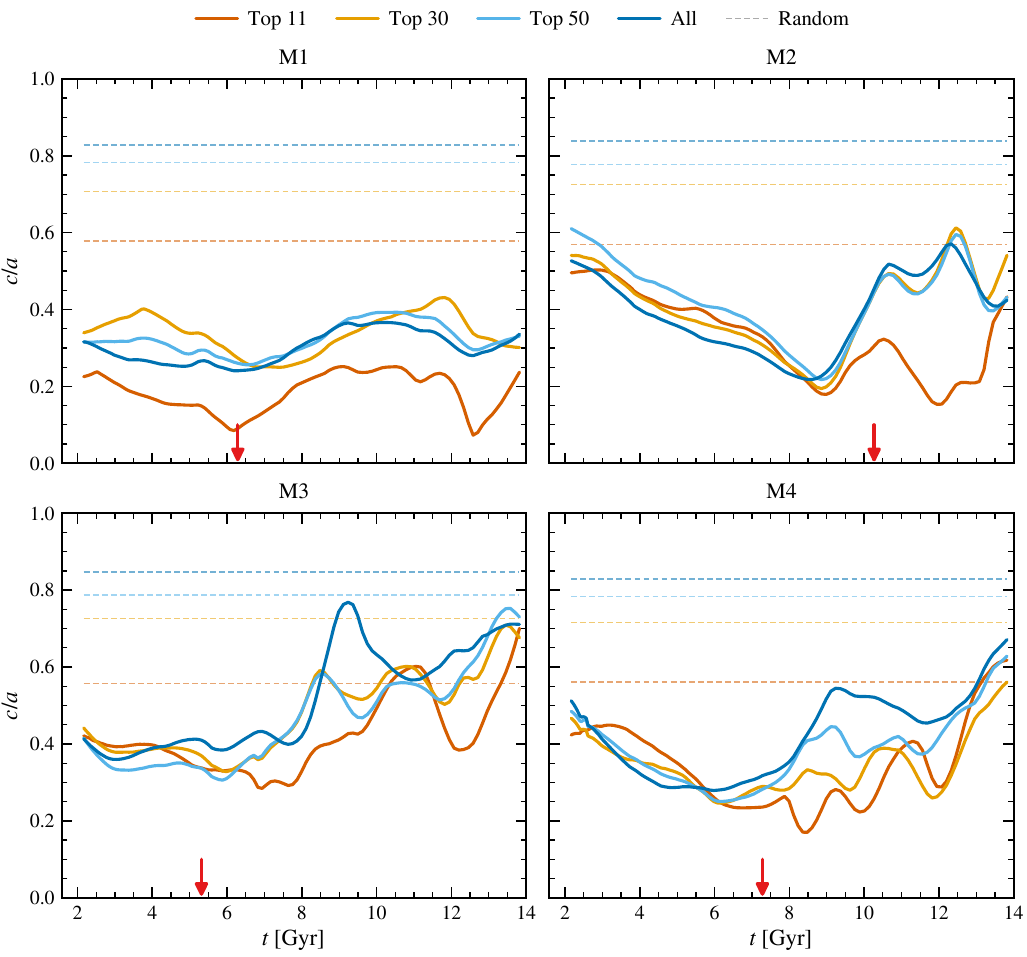}
    \caption{Evolution of the thickness of the satellite plane, measured by 
    $c/a$, calculated with different numbers of satellites. The thin dashed lines show, in the same colours, the mean $c/a$ of isotropic samples with the same number of satellites. The red arrow marks the time when the number of satellites within the host's $R_{200}(t)$ first reaches half of the number within $R_{200}$ at $z = 0$.}
    \label{fig:ca_evolution}
\end{figure*}

We show in Fig.~\ref{fig:ca_axis_evolution} the evolution of the plane 
direction over time, calculated using the top 11, 30, 50, and all satellite 
samples for M1--M4. We compute the direction of the plane at various times 
and compare it with the host halo minor axis ($\hat{e}_{3;{\rm halo}}$) at 
$z=0$. To obtain a continuous and smooth evolution of the direction, we 
compute from $z=0$ to earlier snapshots and at each step choose the axis 
closest to the mean direction of the ten previously processed snapshots.

In M1 and M4, $\hat{e}_{3;{\rm halo}}$ remains almost constant in direction 
over the shown period. In contrast, the halo minor axis in M2 and M3 
gradually evolves to the present direction, reflecting ongoing halo assembly. 
As for the satellite planes, we find that with increasing satellite numbers, 
the directions become more stable and closer to 
$\hat{e}_{3;{\rm halo}}$. In contrast, the directions calculated from only 
the top 11 vary considerably, with M3 experiencing a variation of nearly 
$90^{\circ}$. Plane directions derived from all satellites change by less 
than $30^{\circ}$ in the last $4\gyrs$ for M1, M2, and M4.

The evolution of the plane thickness is shown in 
Fig.~\ref{fig:ca_evolution}. The $c/a$ ratio remains low compared to random 
expectations throughout the evolution, suggesting that the satellite plane is 
not a temporary coincidence. Even if the brightest 11 satellites were to 
deviate from the plane, the faint satellites would likely remain in the planar 
configuration. M1 is an exception where both direction and thickness remain 
stable, which can be attributed to its specific large-scale structure 
environment. The plane direction gradually converges to the minor axis of the 
central halo, which may represent the intrinsic direction of the satellite 
plane. This convergence demonstrates that satellite galaxies trace the 
large-scale structure and that larger satellite samples provide a more stable 
and robust determination of the plane direction.

\begin{figure*}
    \includegraphics[width=\textwidth]{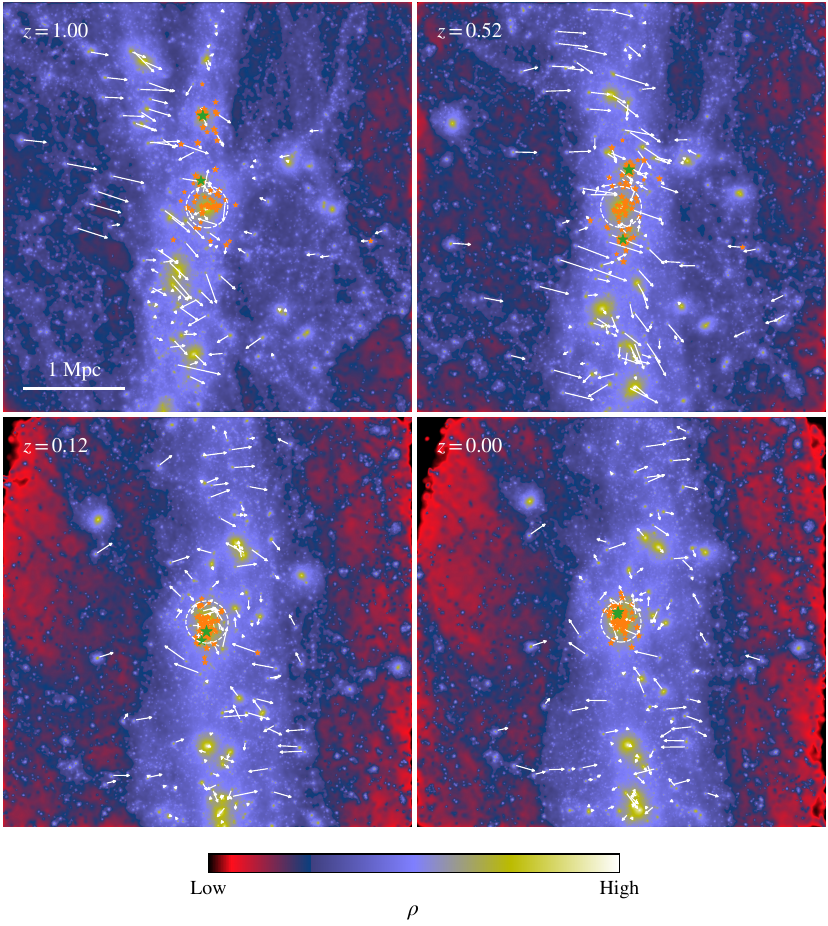}
    \caption{Large-scale structure around the central galaxy at four 
    different redshifts in M1. The colour shows the projected dark matter density. The view of the four subplots is 
    rotated in the same manner as Fig.~\ref{fig:spatial_distribution} such 
    that the plane of satellites is displayed at $y=0$. The stars represent 
    all satellite galaxies surviving within $300\kpc$ at $z=0$, with sizes 
    proportional to stellar mass. The two green stars mark the LMC and SMC 
    analogues. The dashed circle shows the comoving $R_{\rm 200}$ of the host 
    halo. The arrows show the projected velocities of haloes with 
    mass $M > 10^{10}\Msun$. The horizontal bar in the top-left panel indicates 1\,Mpc (comoving).}
    \label{fig:large_scale}
\end{figure*}

Group infall may not tell the whole story. \citet{2015MNRAS.452.1052L} 
suggested that the plane of satellites originates from the geometry of the 
cosmic web. The large-scale structure around M1 at four different redshifts is shown in Fig.~\ref{fig:large_scale}. We find that the analogues of the MW, 
LMC, Gaia-Sausage-Enceladus (GSE), and many massive haloes align along a 
huge filament. This picture supports the hypothesis that satellites were 
accreted onto the MW via group infall from the ambient shear field, resulting 
in strong clustering of orbital poles and the formation of the plane of 
satellites. The combination of group infall and filamentary accretion thus 
appears to drive the formation of the plane of satellites in our \magpie{} 
simulations, consistent with recent findings in TNG50 
\citep{2025MNRAS.544.2241G, 2026MNRAS.551..901G}.

\section{Discussion}
\label{sec:discussion}

The plane of satellite galaxies has long been considered a significant 
challenge to the \lcdm{} model. Recent studies by \citet{2023NatAs...7..376S} 
and \citet{2023NatAs...7..481S} suggest that the observed arrangement may be 
a temporary alignment influenced by the specific radial distribution of the MW 
satellite system. Among the 11 brightest satellites, 9 are located near the 
MW, while the remaining 2 (Leo~I and Leo~II) are situated at considerable 
distances. With only 11 members, such a configuration is not as improbable as 
it may appear: the two most distant satellites contribute most to the moment 
of inertia, and their chance alignment along a similar line of sight accounts 
for much of the apparent thinness of the plane. Detailed trajectory analyses 
predict the eventual departure of these two distant satellites, potentially 
leading to plane dissolution within ${\sim}1$~Gyr.

However, these authors focus primarily on the spatial and kinematic 
distribution of the 11 classical satellites, which introduces statistical 
uncertainties due to the limited sample size. Our results indicate that the 
satellite plane persists when faint satellites are included in the analysis. 
The plane is not merely a temporary coincidence of the brightest satellites 
but reflects a coherent structure that extends to the ultra-faint regime. As 
the number of satellites increases, the orientation of the plane becomes more 
stable over time, potentially lasting for several \gyrs{}. This finding is 
consistent with the emerging picture from large-volume simulations such as 
TNG50, where kinematically persistent planes (KPPs) have been identified in 
${\sim}24$\% of MW-like systems, rising to ${\sim}40$\% for systems with at 
least nine satellites \citep{2025MNRAS.544.2241G}. 
\citet{2026MNRAS.551..901G} have further shown that these KPPs form early 
($T_{\rm uni} \sim 4$~Gyr) and are fossil remnants of high-redshift, 
anisotropic mass collapse driven by the local cosmic web.

These results suggest that the key to judging whether a plane of satellites 
is genuinely highly anisotropic lies in the distribution of the faintest 
satellites. A plane defined by the 11 classical satellites alone can be 
highly anisotropic, as observed in the MW, but this is not necessarily always 
the case: in our simulations the plane inferred from the top 11 satellites 
can temporarily disappear, with its direction varying strongly with time (by 
nearly $90^{\circ}$ in M3; Fig.~\ref{fig:ca_axis_evolution}). When the faint 
satellites are included, the inferred plane direction is far more stable and 
converges to the minor axis of the dark matter halo, indicating that the 
faintest satellites carry the most robust signal of the underlying anisotropy.

The pronounced anisotropy we find among massive, late-accreted satellites is 
primarily linked to group infall associated with the LMC-mass satellite. This 
result aligns with observational inferences that the LMC brought a significant population of 
satellites into the MW halo \citep{2016MNRAS.461.2212J, 2024MNRAS.527..437V, 
2024A&A...685A.111T}. In our \magpie{} simulations, the 
satellites brought in by the LMC-mass satellite retain strongly planar 
configurations (reduced $c/a \sim 0.11$--$0.47$) and dominate the overall anisotropy of the 
satellite system.

The faint satellites ($M_\star \lesssim 10^5\Msun$) also exhibit 
significant anisotropy, though weaker than their more massive counterparts. 
This mass-dependent trend can be understood in the context of hierarchical 
structure formation: more massive satellites form later, are more likely to 
have been accreted in groups, and retain stronger kinematic coherence. Fainter 
satellites, having formed earlier and experienced more orbital mixing, show 
weaker but still significant alignment with the halo minor axis. This 
prediction---that even the faintest satellites should exhibit some degree of 
planar alignment---will be testable with upcoming surveys such as the Legacy 
Survey of Space and Time (LSST) at the Vera C.~Rubin Observatory and the 
Nancy Grace Roman Space Telescope, which are expected to discover hundreds of 
new ultra-faint dwarfs around the MW \citep{2024ApJ...973...85N}. 
Complementary to these imaging surveys, the fourth \textit{Gaia} data 
release \citep[DR4;][]{Gaia_mission_16}, covering 5.5~yr of observations, 
delivers improved proper motions for the known satellites, and its all-sky 
catalogues of RR Lyrae and Cepheid variable stars \citep{Ripepi_26} 
provide standard candles for tracing faint dwarf galaxies and stellar 
streams across the whole sky.

We anticipate that future observations of the six-dimensional phase-space 
information of faint satellite galaxies will provide critical tests of our 
simulation predictions. In particular, the predicted alignment of faint 
satellite orbital poles with the normal of the classical satellite plane (and 
hence with the host halo minor axis) is a robust, falsifiable prediction of 
our model.

\section{Conclusions}
\label{sec:conclusions}

We have investigated the phase-space correlations of faint satellite galaxies 
in four MW-mass host galaxies from the cosmological zoom-in \magpie{} 
simulations. Using the hybrid approach of hydrodynamical simulations combined 
with the \galform{} semi-analytic model, we identified ${\sim}100$ satellite 
galaxies with stellar mass $M_\star > 100\Msun$ within $300\kpc$ of each MW-analogue halo. We characterized the spatial and orbital pole distributions of 
the faintest satellites and compared them to the brightest ones. We examined 
the dependence of the orbital pole distribution on stellar mass and infall 
time, and investigated the influence of the LMC-mass satellite on the formation of the satellite plane.

Our main findings can be summarized as follows:

\begin{enumerate}    \item In our four \magpie{} MW-analogue systems, which host prominent 
    planes of bright classical satellites, faint satellite galaxies are also 
    highly anisotropic. The plane of satellites problem persists even when 
    ultra-faint satellites are included in the analysis. The orbital poles of 
    faint satellites cluster around the same direction as those of the 
    classical bright satellites.    \item In these systems, the satellite plane is not transient but 
    long-lived. Larger satellite samples yield a more robust determination of 
    the plane direction, which converges to the minor axis of the dark matter 
    halo. Whether a satellite system is genuinely highly anisotropic is 
    therefore best judged from the distribution of its faintest satellites: a 
    plane defined by the 11 classical satellites alone can appear highly 
    anisotropic, as in the MW, but its direction can vary strongly with time 
    and the planar configuration can temporarily dissolve.

    \item Massive, late-infalling satellites, and those accreted as part of a 
    group, exhibit stronger co-planarity. The anisotropy is most pronounced 
    among satellites with $M_\star > 10^6\Msun$ that fell in at $z < 1$.

    \item The plane of satellites is largely attributable to group infall 
    brought by the LMC-mass satellite, combined with filamentary accretion from 
the cosmic web. Satellites brought in by the LMC-mass satellite retain strongly 
planar configurations at $z=0$.
\end{enumerate}

In terms of observational predictions, our findings imply the following:

\begin{enumerate}
    \item The faint satellites are predominantly distributed within the same 
    plane defined by the top 11 (classical) satellites.

    \item The most probable direction of the orbital poles of faint satellite 
    galaxies aligns with the normal of the classical satellite plane. This 
    direction also indicates the orientation of the minor axis of the dark 
    matter halo.
\end{enumerate}

In conclusion, by leveraging the complete satellite galaxy samples provided by 
the high resolution of the \magpie{} simulation and the \galform{} 
semi-analytic model, we have demonstrated that the phenomenon of a 
co-rotating satellite plane persists even among the faintest satellites. We 
note that our conclusions are drawn from MW-analogue systems that host a 
classical satellite plane; whether the faintest satellites of systems without 
such a plane are equally anisotropic remains to be tested with larger 
samples. The pronounced anisotropic distribution is observed primarily among massive, 
late-accreted satellites or those brought in by the LMC-mass satellite. Our 
research 
generates specific, testable predictions regarding the phase-space 
distribution of faint satellite galaxies that can be verified through future 
observational campaigns.

\section*{Acknowledgements}

We thank the \eagle{} and \galform{} teams for making their codes and data publicly 
available. XZ acknowledges support from the China Scholarship Council. This 
work is supported by the National Natural Science Foundation of China (NSFC; 
grants Nos. 12588202, 12273053 and 12425303), the National Key Research and 
Development Program of China (No. 2024YFA1611902), the CAS Project for Young 
Scientists in Basic Research (No. YSBR-062), the Strategic Priority Research 
Program of the Chinese Academy of Sciences (No. XDB1160102), the science 
research grants from the China Manned Space Project (No. CMS-CSST-2025-A11), 
and the International Centre of Supernovae (ICESUN), Yunnan Key Laboratory of 
Supernova Research (No. 202505AV340004). CSF acknowledges support from the European 
Research Council through Advanced Investigator Grant DMIDAS (GA 786910). This 
work used the DiRAC@Durham facility managed by the Institute for 
Computational Cosmology on behalf of the STFC DiRAC HPC Facility 
(\url{www.dirac.ac.uk}). The equipment was funded by BEIS capital funding 
via STFC capital grants ST/K00042X/1, ST/P002293/1, ST/R002371/1 and 
ST/S002502/1, Durham University and STFC operations grant ST/R000832/1. 
DiRAC is part of the National e-Infrastructure.

\section*{Data Availability}

The \magpie{} simulation data and the satellite catalogues generated for this work are available 
from the corresponding author upon reasonable request.



\bibliographystyle{mnras}
\bibliography{magpie_II} 


\appendix

\section{Milky Way satellite data}
\label{app:mw_data}

Table~\ref{tab:mw_satellites} lists the MW satellite galaxies used in this 
paper, compiled from \citet{2020AJ....160..124M}. The asterisk (*) marks 
satellites that are likely associated with the LMC 
\citep{2016MNRAS.461.2212J, 2024MNRAS.527..437V}.

\begin{table}
\centering
\renewcommand{\arraystretch}{1.0}
\begin{tabular}{lcc}
\hline\hline
Galaxy Name & $M_V$ & Distance [kpc] \\
\hline
LMC & $-18.12$ & 49.99 \\
SMC & $-16.83$ & 61.27 \\
Sagittarius dSph & $-13.50$ & 18.54 \\
Fornax & $-13.46$ & 149.28 \\
Leo I & $-11.78$ & 257.34 \\
Sculptor & $-10.82$ & 86.00 \\
Leo II & $-9.74$ & 235.89 \\
Carina & $-9.43$ & 106.80 \\
Sextans (1) & $-9.27$ & 88.94 \\
Antlia 2 & $-9.03$ & 132.79 \\
Ursa Minor & $-9.03$ & 77.77 \\
Draco & $-8.71$ & 75.87 \\
Canes Venatici (1) & $-8.59$ & 217.53 \\
Crater 2 & $-8.20$ & 116.41 \\
Bootes (1) & $-6.02$ & 63.99 \\
Hercules & $-5.83$ & 126.22 \\
Centaurus I & $-5.55$ & 112.82 \\
$^*$Sagittarius 2 & $-5.42$ & 66.11 \\
Canes Venatici 2 & $-5.17$ & 160.58 \\
Ursa Major (1) & $-5.12$ & 101.52 \\
Leo IV & $-4.99$ & 154.74 \\
Hydrus I & $-4.71$ & 25.68 \\
Leo V & $-4.61$ & 196.66 \\
Hydra II & $-4.60$ & 131.45 \\
Bootes IV & $-4.53$ & 207.47 \\
Carina II & $-4.50$ & 37.06 \\
$^*$Columba I & $-4.50$ & 186.54 \\
Coma Berenices & $-4.38$ & 44.83 \\
Aquarius II & $-4.36$ & 105.11 \\
Ursa Major II & $-4.25$ & 37.83 \\
$^*$Indus II & $-4.25$ & 207.40 \\
Pisces II & $-4.23$ & 181.95 \\
$^*$Pegasus III & $-4.06$ & 203.17 \\
$^*$Grus II & $-3.92$ & 48.42 \\
$^*$Reticulum II & $-3.88$ & 31.62 \\
Tucana II & $-3.80$ & 53.76 \\
$^*$Horologium I & $-3.55$ & 79.74 \\
$^*$Tucana IV & $-3.51$ & 45.52 \\
$^*$Grus I & $-3.47$ & 116.44 \\
$^*$Pictor I & $-3.45$ & 116.46 \\
$^*$Indus I & $-3.32$ & 94.25 \\
$^*$Reticulum III & $-3.31$ & 91.60 \\
$^*$Phoenix II & $-3.30$ & 80.21 \\
Pictor II & $-3.20$ & 46.48 \\
Bootes II & $-2.94$ & 39.50 \\
$^*$Draco II & $-2.67$ & 23.87 \\
Willman 1 & $-2.53$ & 42.77 \\
Cetus III & $-2.45$ & 255.08 \\
$^*$Tucana III & $-2.41$ & 23.24 \\
Carina III & $-2.40$ & 28.97 \\
$^*$Eridanus III & $-2.37$ & 87.12 \\
Segue 2 & $-1.86$ & 40.66 \\
$^*$Triangulum II & $-1.80$ & 36.46 \\
$^*$Tucana V & $-1.61$ & 52.08 \\
$^*$Horologium II & $-1.56$ & 79.03 \\
Segue (1) & $-1.30$ & 27.81 \\
$^*$DES J0225+0304 & $-1.10$ & 29.33 \\
Virgo I & $-0.33$ & 91.16 \\
$^*$Cetus II & $0.30$ & 28.93 \\
\hline\hline
\end{tabular}
\caption{Catalogue of Milky Way satellite galaxies used in this paper, from 
\citet{2020AJ....160..124M}. Asterisks mark satellites likely associated 
with the LMC \citep{2016MNRAS.461.2212J, 2024MNRAS.527..437V}.}
\label{tab:mw_satellites}
\end{table}

\section{Evolution of the reduced axis ratio}
\label{app:reduced_ca}
\begin{figure}
    \includegraphics[width=\columnwidth]{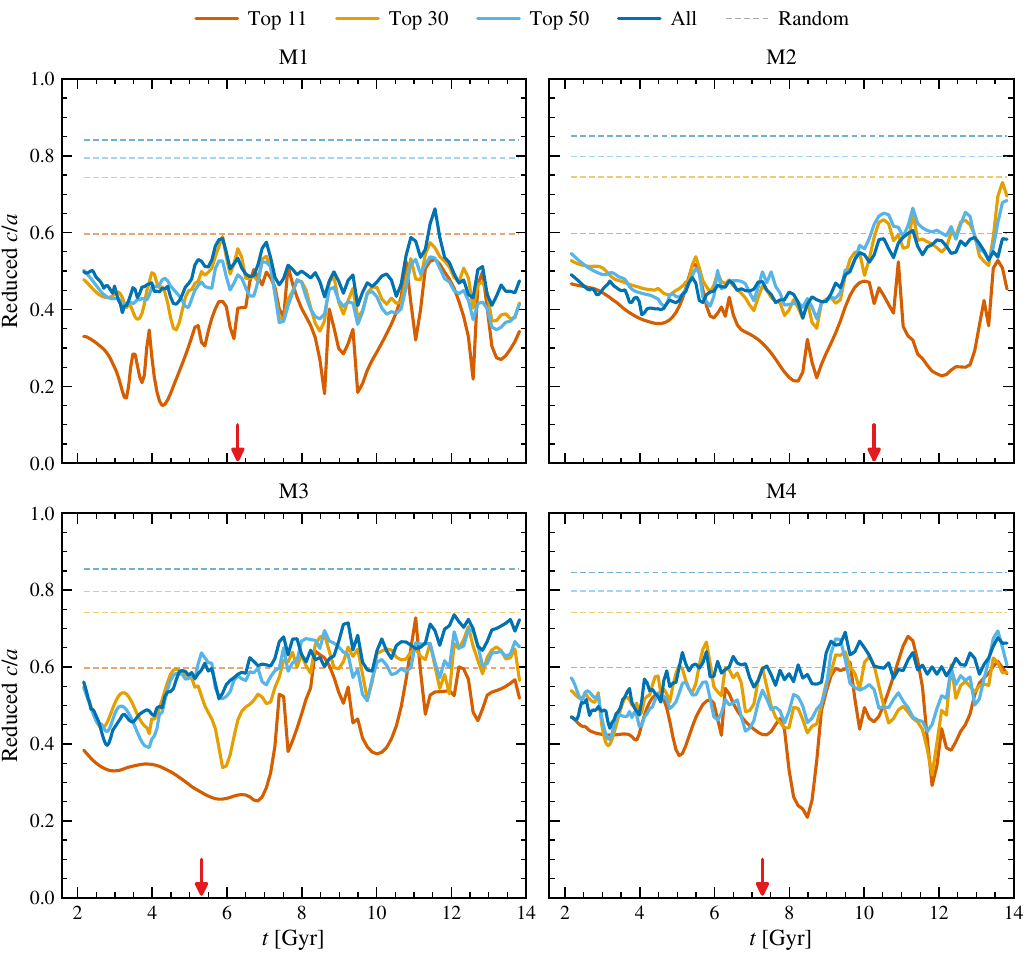}
    \caption{Same as Fig.~\ref{fig:ca_evolution}, but for the reduced $c/a$; the dashed lines show the corresponding isotropic expectation for each sample size.}
    \label{fig:reduced_ca_evolution}
\end{figure}
To assess the sensitivity of our results to the radial
distribution of satellites, we repeat the analysis
presented in Fig.~\ref{fig:ca_evolution} using the
reduced inertia tensor.

As shown in Fig.~\ref{fig:reduced_ca_evolution},
the reduced $c/a$ of the full satellite population
remains well below the isotropic expectation throughout
the period considered in all four haloes.
This demonstrates that the persistent spatial anisotropy
is not solely driven by the radial distribution of
satellites.

\bsp    
\label{lastpage}
\end{document}